\documentclass[superscriptaddress,showpacs,amssymb,10pt,reprint,aps,prd,longbibliography,footinbib,floatfix]{revtex4-2}

\usepackage{graphicx,epsfig,amssymb}
\usepackage{amsmath,amsfonts, times}
\usepackage{bm} 
\usepackage{epstopdf}
\usepackage[linktocpage,colorlinks]{hyperref}
\usepackage[caption=false]{subfig}
\usepackage[usenames]{color}     
\usepackage{natbib}
\usepackage{subfig}
\usepackage{float}
\usepackage{comment}
\usepackage{mathrsfs}
\usepackage[utf8x]{inputenc}
\usepackage{soul}
\usepackage[dvipsnames]{xcolor}
\usepackage[normalem]{ulem}
 \usepackage{amsmath}

\begin{document}
\title{\large Curvature singularities and horizon obstruction in power-law k-essence}

\author{Gabriel P. Ribeiro}
\email{gabriel.ribeiro@icen.ufpa.br}
\affiliation{Programa de P\'os-Gradua\c{c}\~{a}o em F\'{\i}sica, Universidade 
	Federal do Par\'a, 66075-110, Bel\'em, Par\'a, Brazil.}
	
\author{Carlos A. R. Herdeiro}	
\email{herdeiro@ua.pt}
\affiliation{Programa de P\'os-Gradua\c{c}\~{a}o em F\'{\i}sica, Universidade 
	Federal do Par\'a, 66075-110, Bel\'em, Par\'a, Brazil.}
\affiliation{Departamento de Matem\'atica da Universidade de Aveiro and Centre for Research and Development  in Mathematics and Applications (CIDMA), Campus de Santiago, 3810-183 Aveiro, Portugal.}

\author{Lu\'is C. B. Crispino}
\email{crispino@ufpa.br}
\affiliation{Programa de P\'os-Gradua\c{c}\~{a}o em F\'{\i}sica, Universidade 
	Federal do Par\'a, 66075-110, Bel\'em, Par\'a, Brazil.}

\begin{abstract}
We investigate static, spherically symmetric solutions of General Relativity minimally coupled to shift-symmetric \(P(X)\) scalar fields. Requiring the radial scalar equation to be separable restricts the kinetic function to two classes, of which the power-law family \(P(X)=\beta X^n\) is locally hyperbolic for \(X\neq 0\) and \(n>1/2\). For the non-trivial, symmetry-inheriting power-law sector, we show that any finite-area zero of the static Killing norm is necessarily a curvature singularity, since \(R_{\mu\nu}R^{\mu\nu}\) diverges as \(g_{tt}\to 0\).
We then examine in detail the conformally invariant model \(P(X)=\beta X^2\) and obtain an exact scalar-vacuum solution whose geometry is isometric to a Rastall gravity solution. In its k-essence realization, the spacetime consists of two disconnected regions separated by a spherical curvature singularity. The exterior region is static and asymptotically Minkowskian, although its slow asymptotic fall-off leads to a divergent ADM mass, whereas the inner region has Kantowski-Sachs character, is foliated by trapped two-spheres, suffers from a ghost instability, and possesses a central curvature singularity.
Remarkably, at the outer singularity both the scalar field and its radial derivative remain finite, while the kinetic invariant diverges. Radial null geodesics reach this singular boundary
in finite affine parameter, and outgoing null rays
can propagate from arbitrarily close to it to
arbitrarily large radii. The exterior region also
possesses an unstable photon sphere, classifying
the spherical singularity as weakly naked. These results provide an explicit curvature obstruction to regular black-hole horizons in radial power-law k-essence and complement existing no-hair and horizon no-go results.
\end{abstract}

\date{December 2026}

\maketitle

\section{Introduction}

Scalar fields provide one of the simplest extensions of vacuum General Relativity (GR), yet their interplay with black-hole geometry is remarkably restrictive. A central question is whether a non-trivial scalar configuration can coexist with a regular event horizon while preserving the symmetries of the spacetime. For minimally coupled canonical scalar fields, classical no-hair results show that stationary, asymptotically flat black holes cannot generically support symmetry-inheriting scalar hair under suitable regularity and positivity assumptions~\cite{bekenstein1972nonexistence,bekenstein1995novel,Herdeiro2015}. The obstruction is illustrated explicitly by the Fisher--Janis-Newman-Winicour (FJNW) solution~\cite{Fisher1999,Janis1968}: a non-trivial, static and spherically symmetric massless scalar field is possible, but the surface that would correspond to the Schwarzschild horizon is replaced by a curvature singularity. Beyond spherical symmetry, explicit asymptotically flat, multipolar solutions are still known and are generically singular at the horizon~\cite{Herdeiro:2024oxn}.

This tension between non-trivial scalar structure and horizon regularity naturally extends beyond canonical scalar fields. In k-essence, or \(P(X)\) theories, the scalar Lagrangian is an arbitrary function of the kinetic invariant
\[
X\equiv -\frac{1}{2}\nabla_\mu\Phi\nabla^\mu\Phi,
\]
allowing for nonlinear kinetic dynamics~\cite{armendariz1999k,chiba2000kinetically,armendariz2001essentials}. Static and spherically symmetric k-essence configurations have been considered in several contexts~\cite{armendariz2005haloes}, while no-hair and horizon no-go results considerably constrain their black hole sector. In particular, stationary asymptotically flat black holes are excluded for broad classes of non-canonical scalar theories~\cite{graham2014nonexistence}, and a finite-radius regular Killing horizon in static, spherically symmetric k-essence is incompatible with a finite \(P_X\) under the assumptions of Ref.~\cite{bronnikov2016horizons}. These results raise a complementary question: when a non-trivial radial \(P(X)\) configuration drives the norm of the static Killing field to zero, what geometrical structure replaces a regular horizon? And, can one obtain an explicit solution in closed form?

In this work we address these questions for shift-symmetric \(P(X)\) theories minimally coupled to GR. We first identify the theories for which the radial scalar equation becomes separable in a general static and spherically symmetric geometry. Separability restricts \(P(X)\) to a power-law family and a logarithmic family. Requiring a real power-law model on the static radial branch and local hyperbolicity of the scalar equation selects the sector \(P(X)=\beta X^n\), with integer \(n\geq1\). In this sector the scalar equation can be integrated entirely in terms of the metric functions, which makes it possible to derive a general invariant statement about candidate horizons.

Our main result is that, for a non-trivial symmetry-inheriting radial scalar field in the power-law sector, any finite-area zero of the static Killing norm is necessarily a curvature singularity. More precisely, using the integrated scalar equation and Einstein's equations, we show that
\[
g_{tt}\rightarrow0
\qquad\Longrightarrow\qquad
R_{\mu\nu}R^{\mu\nu}\rightarrow\infty,
\]
provided the scalar charge is nonzero and the area of the symmetry two-spheres remains finite and non-vanishing. Thus, within the sector considered here, the obstruction to a regular black hole horizon can be stated directly in terms of a curvature invariant. This complements the earlier horizon no-go theorem of Ref.~\cite{bronnikov2016horizons}, while making explicit how the loss of regularity occurs in the power-law family.

We then study in detail the conformally invariant case
\[
P(X)=\beta X^2,
\]
for which the Einstein equations admit an exact solution. An isometric geometry was previously obtained in Rastall gravity coupled to a scalar field~\cite{bronnikov2016static}, and its appearance in the \(X^2\) k-essence sector is consistent with the known k-essence--Rastall duality~\cite{bronnikov2017duality}. Here we derive the solution directly in GR coupled to \(P(X)=\beta X^2\) and investigate its scalar-field and global properties. The spacetime consists of two disconnected regions separated by a spherical curvature singularity at the zero of the static Killing norm. The exterior branch is static and asymptotically Minkowskian, although its slow asymptotic fall-off leads to a divergent ADM mass. The second branch has Kantowski-Sachs character, is foliated by trapped symmetry two-spheres, and is affected by a ghost instability.

The scalar realization also displays a distinctive feature. At the spherical singularity, both the scalar field and its derivative with respect to the areal radius remain finite, whereas the kinetic invariant \(|X|\) diverges. Thus the singularity is associated with a blow-up of the kinetic sector rather than of the scalar amplitude itself. Moreover, radial null geodesics reach the singular boundary in finite affine parameter and can emerge into the exterior region, making the singularity visible to arbitrarily distant observers. The exterior spacetime also possesses an unstable photon sphere and is therefore weakly naked in the usual classification~\cite{virbhadra2002gravitational}.

These results provide a concrete realization of the relation between scalar hair and horizon regularity. The curvature obstruction derived here follows directly from the Einstein equations and does not rely on the Bekenstein integration argument. Nevertheless, it is consistent with the broader no-hair picture: the explicit \(X^2\) solution violates the regularity condition at the inner boundary of the exterior region and, independently, the scalar fall-off required at spatial infinity. 

The paper is organized as follows. In Sec.~\ref{sec:field_equations}, we study P-scalar theories minimally coupled to GR. Assuming the spacetime to be static and spherically symmetric, and requiring the radial field equations to be separable, we identify two classes of models: power-law and logarithmic. Hyperbolicity selects the power-law model, for which we obtain the derivative of the scalar field by integrating the radial equation once. Using this result, we derive the Einstein field equations and prove that, for spacetimes supported by this class of theories, any finite-area zero of the static Killing norm is a curvature singularity. In Sec.~\ref{sec:analyt}, we analyze an exact solution to the Einstein equations coupled to the $P(X)=\beta X^2$ theory, confirming this general result by showing that the would-be horizon is a spherical curvature singularity. We further examine the energy conditions and null expansions on both solution branches, as well as null geodesic completeness and the existence of photon spheres. Throughout this work, we use units such that \(G=c=1\), set \(\kappa\equiv8\pi G=8\pi\), and adopt the metric signature \((-+++)\).

\section{Field equations}
\label{sec:field_equations}

We investigate static and spherically symmetric solutions of GR minimally coupled to a shift-symmetric \(P\)-scalar theory. Shift symmetry implies that the scalar-field Lagrangian depends only on the kinetic invariant,
\[
\mathscr{L}=P(X)\textcolor{blue}{,}
\]
with $P(X)$ being a generic function of the kinetic invariant. Let us consider the following ansatz for a static and spherically symmetric spacetime,
\begin{equation}
\label{eqn:lineelement}
ds^2=-e^{\nu(r)}dt^2+e^{\lambda(r)}dr^2+e^{\gamma(r)}d\Omega^2,
\end{equation}
where \(d\Omega^2\) is the line element of a unit 2-sphere. Assuming that the scalar field inherits the spacetime symmetries, we take \(\Phi=\Phi(r)\). The kinetic invariant,
\[
X\equiv-\frac{1}{2}g^{\mu\nu}\nabla_\mu\Phi\nabla_\nu\Phi,
\]
then becomes
\begin{equation}
\label{eqn:X}
X=-\frac{1}{2}e^{-\lambda(r)}\Phi'(r)^2\textcolor{blue}{,}
\end{equation}
where a prime denotes differentiation with respect to the radial coordinate. The scalar-field equation of motion is
\begin{equation}
\label{eqn:KGPX}
\frac{P_{XX}}{P_X}\nabla_\mu X\nabla^\mu\Phi
+\nabla_\mu\nabla^\mu\Phi=0,
\end{equation}
where \(P_X=dP/dX\) and \(P_{XX}=d^2P/dX^2\). Substituting Eq.~\eqref{eqn:X} into Eq.~\eqref{eqn:KGPX}, one obtains
\begin{align}
\label{eqn:KGT1}
\frac{P_{XX}}{P_X}X
\left(
2\frac{\Phi''(r)}{\Phi'(r)}-\lambda'(r)
\right)
&+\gamma'(r)-\frac{\lambda'(r)}{2}
\nonumber\\
&+\frac{\nu'(r)}{2}
+\frac{\Phi''(r)}{\Phi'(r)}
=0.
\end{align}

A straightforward way to solve Eq.~\eqref{eqn:KGT1} is to require it to be separable, namely,
\begin{equation}
\frac{\Phi''(r)}{\Phi'(r)}+f(r)=0,
\end{equation}
for some function \(f(r)\). Equation~\eqref{eqn:KGT1} then implies
\begin{equation}
\frac{P_{XX}}{P_X}=\frac{\alpha}{X}.
\end{equation}
Integrating this relation, the shift-symmetric \(P\)-scalar theories satisfying the separability condition are
\begin{equation}
\label{eqn:powerlaw}
P(X)=
\begin{cases}
\beta |X|^n+\Lambda, & \alpha\neq-1,\\[2mm]
\beta\log|X|+\Lambda, & \alpha=-1,
\end{cases}
\qquad
n\equiv\alpha+1,
\end{equation}
where \(\beta\) and \(\Lambda\) are constants. The constant \(\Lambda\) may be set to zero when asymptotically Minkowski solutions are imposed. Since \(X<0\) on the static radial branch, \(X^n\) is not, in general, a single-valued real function for arbitrary real \(n\). In what follows, we restrict ourselves to integer values
of $n$ and adopt the monomial form
$P(X)=\beta X^n$, absorbing the constant sign factor
into $\beta$ on the static radial branch.

The scalar-field equation can be written in terms of an effective inverse metric as
\begin{equation}
h^{\mu\nu}\nabla_\mu\nabla_\nu\Phi=0,
\end{equation}
where
\begin{equation}
\label{eqn:effmetric}
h^{\mu\nu}
=
P_Xg^{\mu\nu}
-P_{XX}\nabla^\mu\Phi\nabla^\nu\Phi.
\end{equation}
The effective metric determines the characteristic cones of scalar perturbations~\cite{babichev2008k,sawicki2025causality}; see also Refs.~\cite{aharonov1969superluminal,armendariz2005haloes,rendall2006dynamics}. Local hyperbolicity requires \(h^{\mu\nu}\) to have Lorentzian signature, which, for the configurations considered here, amounts to
\begin{equation}
\label{eqn:hyperbolic}
1+\frac{2XP_{XX}}{P_X}>0.
\end{equation}
For the logarithmic model in Eq.~\eqref{eqn:powerlaw}, the left-hand side of Eq.~\eqref{eqn:hyperbolic} is equal to \(-1\), and the theory is therefore not hyperbolic in this sector. For the power-law family, instead,
\[
1+\frac{2XP_{XX}}{P_X}=2n-1,
\]
so the scalar equation is locally hyperbolic wherever \(X\neq0\) provided \(n>1/2\). Together with the restriction to integer \(n\), this selects
\[
n=1,2,3,\ldots.
\]

For the power-law models, Eq.~\eqref{eqn:KGT1} can then be integrated to give
\begin{equation}
\label{eqn:phisol}
\Phi'(r)
=
q\,
\exp\left[
\frac{
2\gamma(r)+\nu(r)+(1-2n)\lambda(r)
}{
2(1-2n)
}
\right],
\end{equation}
where \(q\) is an integration constant playing the role of a scalar-charge parameter. Thus, within this class, the radial dependence of the scalar field is completely determined by the metric functions, substantially simplifying the coupled Einstein-scalar system.

For \(P(X)=\beta X^n\), the stress-energy tensor is
\begin{equation}
\label{eqn:stress-energy}
T_{\mu\nu}
=
\beta X^{n-1}
\left(
n\nabla_\mu\Phi\nabla_\nu\Phi
+Xg_{\mu\nu}
\right),
\end{equation}
where \(\beta\) is a parameter of the theory. We define the Einstein equations as
\begin{equation}
E_{\mu\nu}
\equiv
G_{\mu\nu}-\kappa T_{\mu\nu}=0.
\end{equation}

We now choose the areal-radius gauge,
\[
e^{\gamma(r)}=r^2.
\]
Solving \(E_{rr}=0\) for \(\lambda(r)\) yields
\begin{equation}
\label{eqn:lambdasol}
\lambda(r)
=
\log\left[
\frac{
2^n\left(1+r\nu'(r)\right)
}{
2^n
-(-1)^n(2n-1)\mathfrak{g}\,
r^{\frac{2}{1-2n}}
e^{\frac{n\nu(r)}{1-2n}}
}
\right],
\end{equation}
where
\begin{equation}
\mathfrak{g}\equiv\kappa\beta q^{2n}.
\end{equation}
Substituting Eq.~\eqref{eqn:lambdasol} into \(E_{tt}=0\) and \(E_{\theta\theta}=0\), one obtains
\begin{widetext}
\begin{equation}
\frac{
(2+r\nu'(r))\nu'(r)+r\nu''(r)
}{
1+r\nu'(r)
}
-
\frac{
(-1)^n\mathfrak{g}
e^{\frac{n\nu(r)}{1-2n}}
r^{\frac{1+2n}{1-2n}}
\left[nr\nu'(r)+2n-2\right]
}{
(-1)^n\mathfrak{g}(2n-1)
e^{\frac{n\nu(r)}{1-2n}}
r^{\frac{2}{1-2n}}
-2^n
}
=0.
\label{eqn:nueq}
\end{equation}
\end{widetext}
Although Eq.~\eqref{eqn:nueq} does not readily admit an explicit solution for arbitrary $n$, the integrated scalar-field equation,
together with Einstein's equations, allows us to establish
an important general property of the resulting spacetimes.

For the power-law model, Einstein's equations imply
\[
R_{\mu\nu}R^{\mu\nu}
=
\kappa^2 T_{\mu\nu}T^{\mu\nu}.
\]
Using Eq.~\eqref{eqn:phisol}, one finds
\begin{align}
\label{eqn:singularity}
T_{\mu\nu}T^{\mu\nu}
&=
4P_X^2X^2-4PP_XX+4P^2
\nonumber\\
&=
4\beta^2(n^2-n+1)X^{2n}
\nonumber\\
&=
4^{1-n}\beta^2q^{4n}(n^2-n+1)
e^{-\frac{4n\gamma(r)}{2n-1}}
e^{-\frac{2n\nu(r)}{2n-1}}.
\end{align}
Therefore, for a non-trivial scalar configuration (\(q\neq0\)), \(n\geq1\), and a candidate surface \(r=r_h\) with finite and non-vanishing area,
\[
0<e^{\gamma(r_h)}<\infty,
\]
the condition
\[
e^{\nu(r_h)}=0
\]
implies
\[
R_{\mu\nu}R^{\mu\nu}\rightarrow\infty
\qquad
\text{as}
\qquad
r\rightarrow r_h.
\]
Hence, within the static, spherically symmetric, symmetry-inheriting power-law sector considered here, any finite-area zero of the static Killing norm is a curvature singularity.

Curvature singularities in scalar-vacuum spacetimes are, of course, not new. The canonical FJNW solution~\cite{Fisher1999,Janis1968} provides the best-known example, and Chase~\cite{chase1970event} showed that a non-trivial canonical scalar field in a static and spherically symmetric spacetime obstructs the existence of a regular horizon. For k-essence, related restrictions on finite-radius Killing horizons were obtained in Ref.~\cite{bronnikov2016horizons}. The result above makes this obstruction explicit, within the separable power-law sector, through the divergence of a curvature invariant.

This loss of horizon regularity is also consistent with the no-scalar-hair arguments for non-canonical scalar fields~\cite{graham2014stationary,graham2014nonexistence}. Under the usual regularity and asymptotic assumptions, and provided \(P_X\) does not change sign in the exterior region, an integration-by-parts argument applied to the scalar equation implies that the scalar field must be trivial. Here, by contrast, the candidate inner boundary \(\mathcal{H}\) is necessarily non-regular whenever the scalar charge is nonzero, invalidating one of the assumptions required by the argument.

It is worth emphasizing that the breakdown of regularity at \(\mathcal{H}\) need not be the only violated assumption. In the explicit solution studied in Sec.~\ref{sec:analyt}, both the regularity of the inner boundary and the required asymptotic behavior of the scalar field fail.

\section{Analytic solution}
\label{sec:analyt}

For a general shift-symmetric \(P\)-scalar theory, the trace of the stress-energy tensor is
\begin{equation}
T=4P-2XP_X.
\end{equation}
Requiring \(T=0\) selects the non-trivial power-law model
\[
P(X)=\beta X^2.
\]
In four spacetime dimensions, the corresponding matter action is conformally invariant. Indeed, under
\[
g_{\mu\nu}\rightarrow\tilde{g}_{\mu\nu}
=\Omega^2(x)g_{\mu\nu},
\]
one has
\[
X\rightarrow\tilde X=\Omega^{-2}(x)X,
\qquad
\sqrt{-g}\rightarrow\sqrt{-\tilde g}
=\Omega^4(x)\sqrt{-g},
\]
and therefore
\begin{equation}
\sqrt{-g}\,\beta X^2
=
\sqrt{-\tilde g}\,\beta\tilde X^2.
\end{equation}
Correspondingly, the stress-energy tensor is traceless and the Ricci scalar vanishes through Einstein's equations. For \(n=2\), Eq.~\eqref{eqn:nueq} reduces to
\begin{equation}
\label{eqn:eqr2}
\frac{
(2+r\nu'(r))\nu'(r)+r\nu''(r)
}{
1+r\nu'(r)
}
-
\frac{
2\mathfrak{g}\left(1+r\nu'(r)\right)
}{
3\mathfrak{g}r
-4r^{5/3}e^{2\nu(r)/3}
}
=0.
\end{equation}

On the static radial branch, where \(X<0\), the no-ghost condition requires~\cite{sawicki2025causality}
\begin{equation}
\label{eqn:noghost1}
P_X>0.
\end{equation}
Since \(P_X=2\beta X\), this implies
\[
\beta<0,
\]
and therefore, for \(n=2\),
\[
\mathfrak{g}=\kappa\beta q^4<0.
\]
The scalar-field equation gives
\begin{equation}
\label{eqn:scalarfield}
\Phi'(r)
=
q\,r^{-2/3}
e^{[3\lambda(r)-\nu(r)]/6},
\end{equation}
with
\begin{equation}
\label{eqn:lambdasol2}
\lambda(r)
=
\log\left[
\frac{
4+4r\nu'(r)
}{
4-3\mathfrak{g}r^{-2/3}e^{-2\nu(r)/3}
}
\right].
\end{equation}

An analytic solution of Eq.~\eqref{eqn:eqr2} can be obtained by introducing
\begin{equation}
\omega(r)
=
e^{2\nu(r)/3}r^{2/3}.
\end{equation}
The resulting equation is separable and, after integration, reduces to a cubic equation. Choosing its real root gives
\begin{equation}
\nu(r)=\log\zeta(r),
\end{equation}
where
\begin{equation}
\zeta(r)
=
1-\frac{2M}{r}
+
\frac{
9\mathfrak{g}
\left[\Sigma(r)^2+3\mathfrak{g}\right]
}{
8r\Sigma(r)
},
\end{equation}
and
\begin{equation}
\Sigma(r)
=
\left[
4(r-2M)
+
\sqrt{
16(r-2M)^2-27\mathfrak{g}^3
}
\right]^{1/3}.
\end{equation}
The spacetime metric can then be written as
\begin{equation}
\label{eqn:solution}
ds^2
=
-\zeta(r)dt^2
+
\frac{
r\zeta'(r)+\zeta(r)
}{
\zeta(r)
-\dfrac{3\mathfrak{g}\zeta(r)^{1/3}}{4r^{2/3}}
}
dr^2
+r^2d\Omega^2.
\end{equation}
In what follows, we restrict our analysis to
$M>0$ and $\mathfrak{g}<0$, with all cube roots understood
as real cube roots.

\begin{figure}[t]
    \centering
    \includegraphics[width=\linewidth]{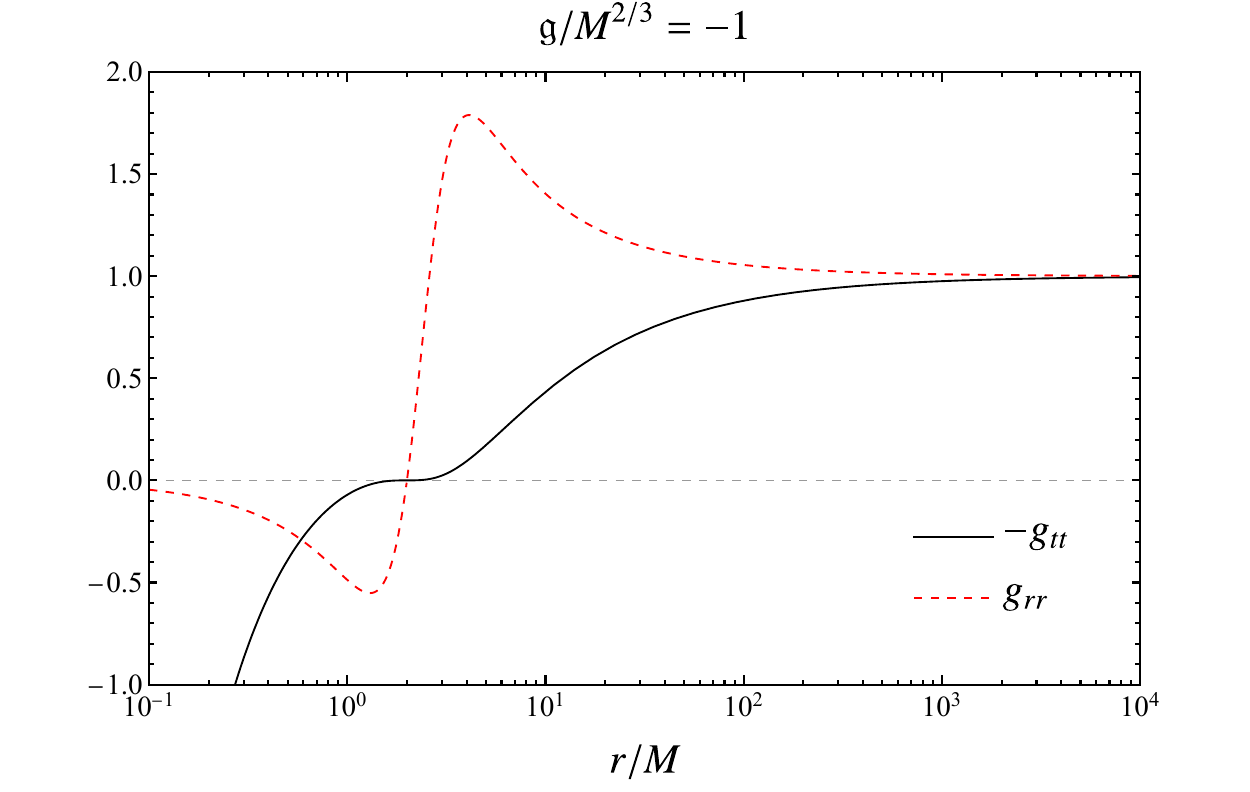}
    \caption{Metric coefficients for the solution~\eqref{eqn:solution}. The static Killing norm vanishes at \(r=2M\), where the two disconnected branches meet at a curvature singularity.}
    \label{fig:metricfunctions}
\end{figure}

\begin{figure}[b]
    \centering
    \includegraphics[width=\linewidth]{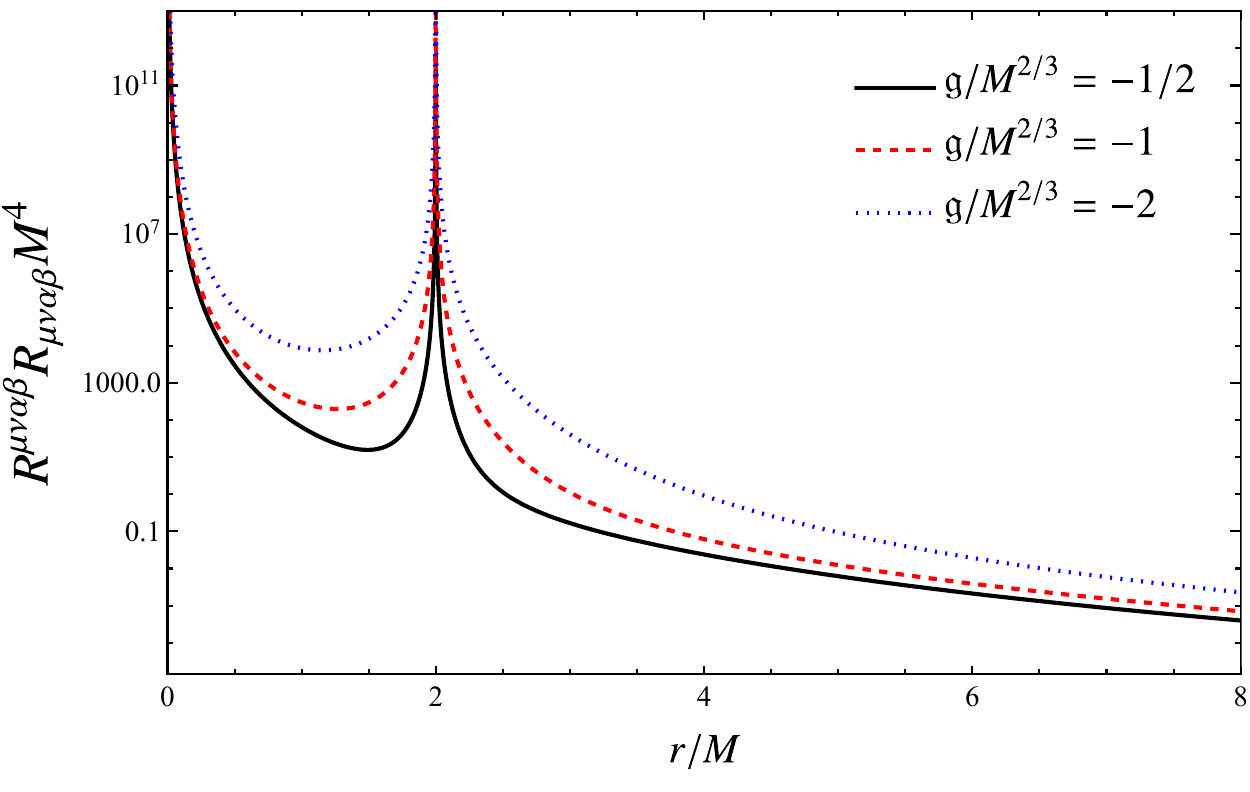}
    \caption{Kretschmann scalar as a function of the areal radius. It diverges both at \(r=0\) and at the spherical singularity \(r=2M\).}
    \label{fig:curvature}
\end{figure}

The exterior region $(r>2M)$ of Eq.~\eqref{eqn:solution} is asymptotically Minkowskian and reduces to the Schwarzschild solution in the limit \(q\rightarrow0\). The metric coefficients are shown in Fig.~\ref{fig:metricfunctions}. At \(r=2M\), the norm of the static Killing vector vanishes. By the result of Sec.~\ref{sec:field_equations}, this surface is necessarily a curvature singularity for a non-trivial scalar configuration. This is confirmed by the Kretschmann scalar, shown in Fig.~\ref{fig:curvature}, which diverges at \(r=2M\). The Kretschmann scalar also diverges at \(r=0\), so that the geometry contains two curvature singularities separated by two disconnected Lorentzian regions.

For \(0<r<2M\), the causal characters of the \(t\) and radial directions are interchanged. This branch may therefore be interpreted as a cosmological region of Kantowski--Sachs type~\cite{kantowski1966some}.

From Eqs.~\eqref{eqn:solution} and~\eqref{eqn:phisol}, the radial derivative of the scalar field can be written as
\begin{equation}
\Phi'(r)
=
\frac{
4q
}{
\left(
\Sigma(r)
+\dfrac{3\mathfrak{g}}{\Sigma(r)}
\right)^2
-3\mathfrak{g}
}.
\end{equation}
This expression can be integrated explicitly, yielding
\begin{equation}
\label{eqn:phifield}
\Phi(r)
=
\frac{3q}{2}
\left(
\Sigma(r)
+\frac{3\mathfrak{g}}{\Sigma(r)}
\right)
+\Phi_0.
\end{equation}

Since the regions \(r>2M\) and \(0<r<2M\) are separated by a curvature singularity, there is no requirement that the additive integration constant \(\Phi_0\) take the same value on both disconnected components. Owing to the shift symmetry, however, \(\Phi_0\) carries no local physical significance and may be set to zero on either branch. Moreover,
\[
\Phi\sim 3q\,r^{1/3}
\qquad
(r\rightarrow\infty),
\]
so \(\Phi_0\) does not affect the leading asymptotic behavior.

\begin{figure}[t]
    \centering
    \includegraphics[width=\linewidth]{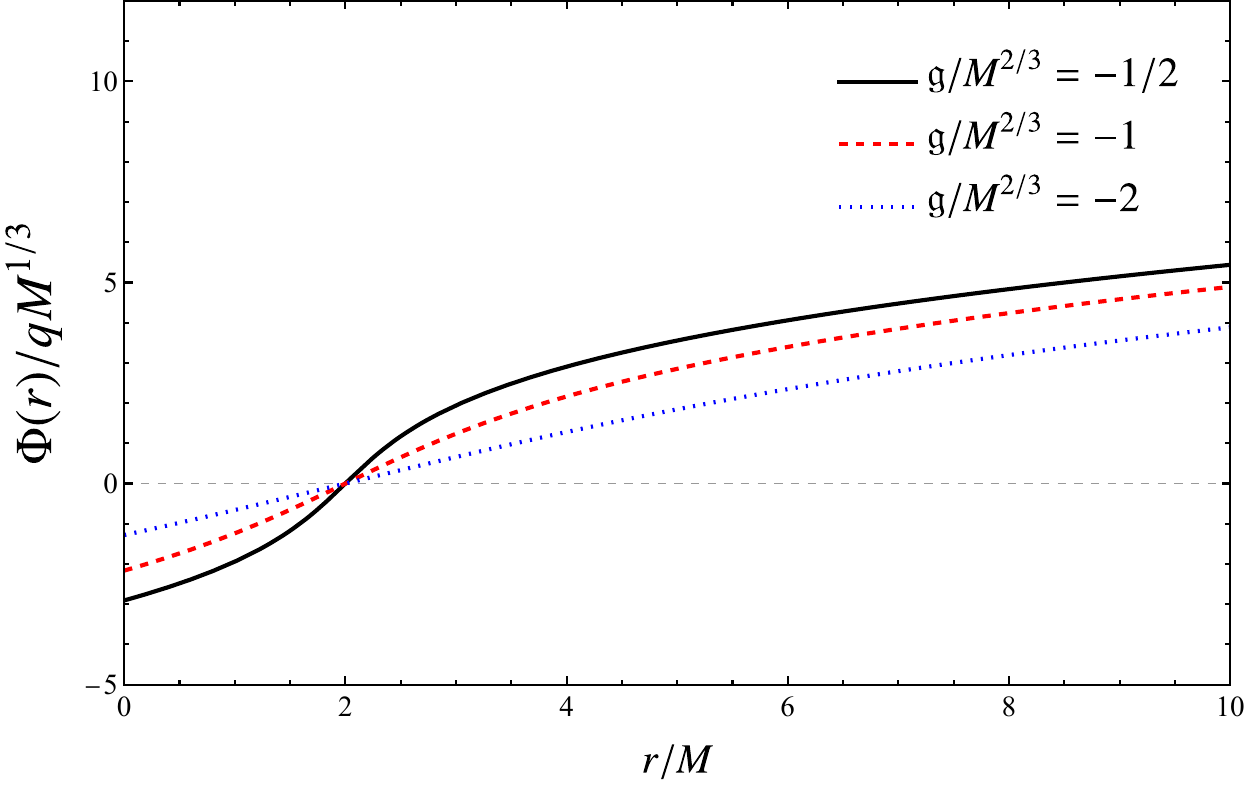}
    \includegraphics[width=\linewidth]{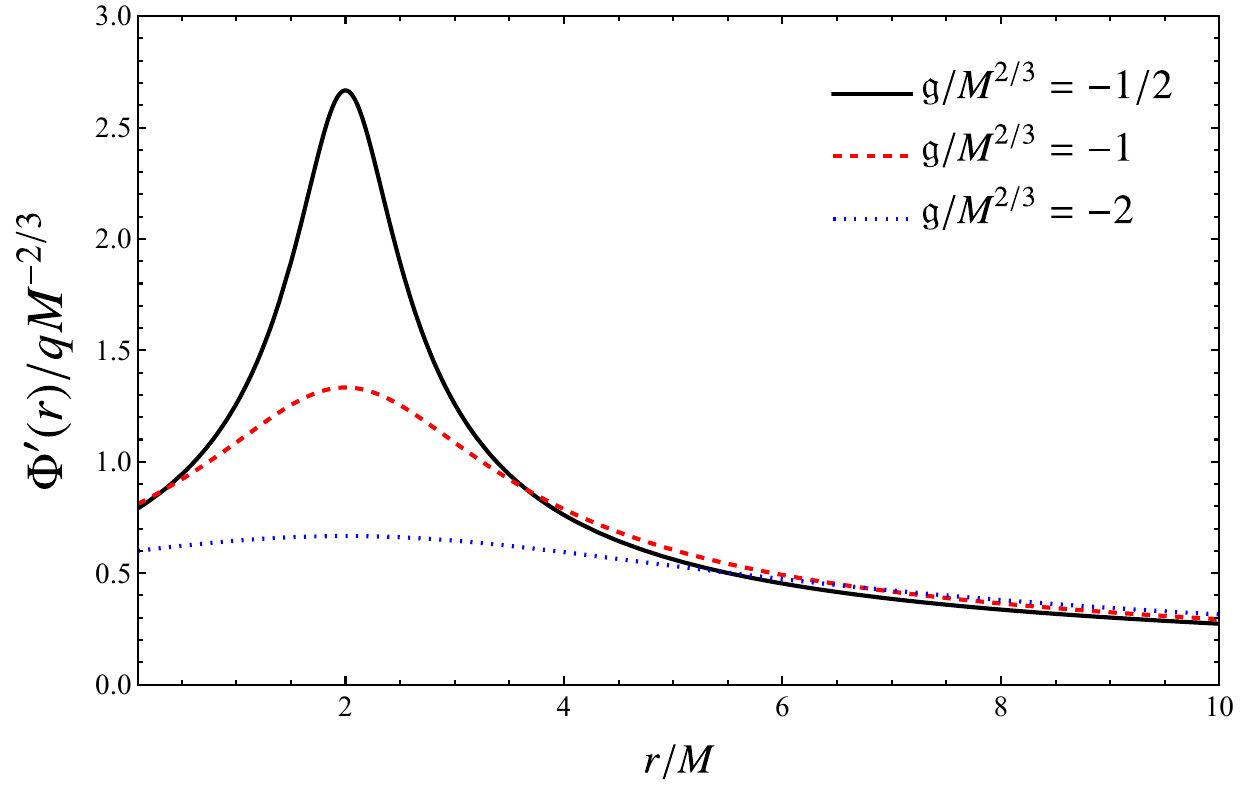}
    \caption{Scalar-field profile (upper panel) and its radial derivative (lower panel) for different values of \(\mathfrak{g}\), with \(\Phi_0=0\). The field grows asymptotically, whereas its derivative approaches zero. Both remain finite as \(r\rightarrow2M\).}
    \label{fig:scalarfield}
\end{figure}

With \(\Phi_0=0\), the scalar field remains finite as \(r\rightarrow2M\),
\[
\lim_{r\rightarrow2M}\Phi(r)=0,
\]
and its derivative is also finite,
\begin{equation}
\lim_{r\rightarrow2M}\Phi'(r)
=
-\frac{4q}{3\mathfrak{g}}.
\end{equation}
As illustrated in Fig.~\ref{fig:scalarfield}, \(\Phi'(r)\) approaches zero at spatial infinity whereas the scalar field itself grows without bound.

This behavior contrasts with the FJNW solution, for which the scalar field diverges at the curvature singularity. Here, both \(\Phi\) and its derivative with respect to the areal radius remain finite at \(r=2M\), while the kinetic invariant diverges. Thus, the curvature singularity is associated with a blow-up of the kinetic sector rather than of the scalar amplitude itself.

The geometry described by Eq.~\eqref{eqn:solution} was previously obtained, in a different coordinate system, in Rastall gravity~\cite{Rastall:1972swe} minimally coupled to a canonical scalar field~\cite{bronnikov2016static}. In quasiglobal coordinates it takes the form
\begin{equation}
\label{eqn:nonareal}
ds^2
=
-A(x)dt^2
+\frac{dx^2}{A(x)}
+r(x)^2d\Omega^2,
\end{equation}
where
\begin{equation}
A(x)=\frac{x}{r(x)},
\end{equation}
and
\begin{equation}
\label{eqn:rx}
r(x)
=
x-\frac{9\mathfrak{g}}{4}x^{1/3}+2M.
\end{equation}
The two coordinate systems are related by
\begin{equation}
\label{eqn:xSigma}
x^{1/3}
=
\frac{1}{2}
\left(
\Sigma(r)
+\frac{3\mathfrak{g}}{\Sigma(r)}
\right),
\end{equation}
so that $x>0$ corresponds to the exterior region $r>2M.$ In these coordinates, the k-essence scalar field takes the particularly simple form
\begin{equation}
\Phi(x)=3q\,x^{1/3}+\Phi_0.
\end{equation}
In the Rastall realization of Ref.~\cite{bronnikov2016static}, the scalar-field derivative ceases to be real on the branch corresponding to \(r<2M\), which led the authors to exclude that region. The occurrence of the same geometry in the present theory is consistent with the known duality between Rastall gravity and k-essence for this class of configurations~\cite{bronnikov2017duality}.

In the static branch, $r>2M$, the stress-energy tensor in an orthonormal frame can be written as
\[
{T_{\mu}}^{\nu}
=
\operatorname{diag}(-\rho,p_r,p_t,p_t),
\]
with
\begin{equation}
\label{eqn:fluid}
\rho=-p_t=-\beta X^2,
\qquad
p_r=-3\beta X^2.
\end{equation}
Since \(|X|\rightarrow\infty\) at the spherical singularity, the energy density and pressures diverge there. The curvature divergence may therefore be directly associated with the blow-up of the local stress-energy components.

Equation~\eqref{eqn:fluid} also allows the energy conditions to be evaluated. For \(\beta<0\), the null energy condition,
\[
\rho+p_i\geq0,
\]
the weak energy condition,
\[
\rho\geq0,
\qquad
\rho+p_i\geq0,
\]
and the strong energy condition,
\[
\rho+p_i\geq0,
\qquad
\rho+\sum_i p_i\geq0,
\]
are satisfied. The dominant energy condition is violated, since
\[
|p_r|=3\rho>\rho.
\]

On the cosmological branch, \(0<r<2M\), the scalar gradient is timelike and the stress-energy tensor takes the perfect-fluid form~\cite{armendariz2005haloes}
\begin{equation}
P=\beta X^2,
\qquad
\rho=2XP_X-P=3\beta X^2,
\end{equation}
with
\[
p_r=p_t=P.
\]
Since \(\beta<0\),
\[
\rho<0,
\qquad
\rho+P=4\beta X^2<0,
\]
and therefore the NEC and WEC are violated. The SEC is also violated because
\[
\rho+3P=6\beta X^2<0,
\]
while the DEC fails already because \(\rho<0\). Furthermore, although the hyperbolicity condition~\eqref{eqn:hyperbolic} is satisfied on this branch, the no-ghost condition~\cite{sawicki2025causality},
\begin{equation}
\rho_X
=
P_X+2XP_{XX}
=
6\beta X,
\end{equation}
is violated for \(\beta<0\) and \(X>0\). The cosmological branch is therefore affected by a ghost instability.

The asymptotic behavior of the exterior region follows from
\begin{equation}
e^{\nu(r)}
\sim
1+\frac{9\mathfrak{g}}{4r^{2/3}},
\qquad
e^{\lambda(r)}
\sim
1-\frac{3\mathfrak{g}}{4r^{2/3}},
\qquad
r\rightarrow\infty.
\end{equation}
Thus, the metric approaches the Minkowski metric more slowly than the Schwarzschild and FJNW solutions. The independent non-vanishing orthonormal components of the Riemann tensor behave as
\begin{align}
R_{\hat{0}\hat{1}\hat{0}\hat{1}}
&=
e^{-\frac{\nu+\lambda}{2}}
\frac{d}{dr}
\left[
e^{-\lambda/2}
\frac{d}{dr}e^{\nu/2}
\right]
\sim
\frac{5\mathfrak{g}}{4r^{8/3}},
\nonumber\\
R_{\hat{0}\hat{2}\hat{0}\hat{2}}
&=
R_{\hat{0}\hat{3}\hat{0}\hat{3}}
=
\frac{e^{-\lambda}}{2r}\nu'
\sim
-\frac{3\mathfrak{g}}{4r^{8/3}},
\nonumber\\
R_{\hat{1}\hat{2}\hat{1}\hat{2}}
&=
R_{\hat{1}\hat{3}\hat{1}\hat{3}}
=
\frac{e^{-\lambda}}{2r}\lambda'
\sim
\frac{\mathfrak{g}}{4r^{8/3}},
\nonumber\\
R_{\hat{2}\hat{3}\hat{2}\hat{3}}
&=
\frac{1-e^{-\lambda}}{r^2}
\sim
-\frac{3\mathfrak{g}}{4r^{8/3}},
\end{align}
and therefore vanish at spatial infinity.

The slow \(r^{-2/3}\) fall-off is nevertheless insufficient for a finite ADM mass. Equivalently, the usual asymptotic mass function behaves as
\begin{equation}
M_{\rm ADM}
=
\lim_{r\rightarrow\infty}
\frac{r}{2}
\left(e^{\lambda(r)}-1\right),
\end{equation}
and diverges. This behavior is well known for static k-essence configurations~\cite{armendariz2005haloes}. Thus, although the metric tends to the Minkowski line element and all curvature invariants vanish at infinity, the spacetime does not satisfy the standard asymptotic fall-off required for a finite ADM mass. This contrasts with the FJNW solution, whose asymptotic corrections scale as \(1/r\).

\subsection{Null geodesics and trapped surfaces}

We now examine the causal structure of the two branches. Since the quasiglobal form~\eqref{eqn:nonareal} remains well suited to both regions, it is convenient to use it directly. Introducing an advanced coordinate
\begin{equation}
v
=
t+\int\frac{dx}{A(x)},
\end{equation}
the metric becomes
\begin{equation}
\label{eqn:efmetric}
ds^2
=
-A(x)dv^2
+2\,dv\,dx
+r(x)^2d\Omega^2.
\end{equation}
A convenient pair of radial null vectors satisfying
\[
l^\mu l_\mu=n^\mu n_\mu=0,
\qquad
l^\mu n_\mu=-1,
\]
is
\begin{equation}
l^\mu
=
\left(1,\frac{A}{2},0,0\right),
\qquad
n^\mu
=
(0,-1,0,0),
\end{equation}
where the components refer to \((v,x,\theta,\varphi)\).

For a symmetry 2-sphere, the induced metric is
\begin{equation}
q_{\mu\nu}
=
g_{\mu\nu}
+l_\mu n_\nu
+n_\mu l_\nu,
\end{equation}
and the corresponding null expansions are
\begin{equation}
\label{eqn:expansiondef}
\theta_l
=
q^{\mu\nu}\nabla_\mu l_\nu,
\qquad
\theta_n
=
q^{\mu\nu}\nabla_\mu n_\nu.
\end{equation}
Using Eq.~\eqref{eqn:efmetric}, one obtains
\begin{equation}
\theta_l
=
\frac{A(x)}{r(x)}
\frac{dr}{dx},
\qquad
\theta_n
=
-\frac{2}{r(x)}
\frac{dr}{dx}.
\end{equation}
From Eq.~\eqref{eqn:rx},
\begin{equation}
\frac{dr}{dx}
=
1-\frac{3\mathfrak{g}}{4x^{2/3}}>0,
\end{equation}
since \(\mathfrak{g}<0\). Hence, on the static branch \(x>0\),
\[
\theta_l>0,
\qquad
\theta_n<0,
\]
and the symmetry 2-spheres are normal. On the cosmological branch \(x<0\), choosing the future direction toward decreasing \(x\), one instead has
\[
\theta_l<0,
\qquad
\theta_n<0,
\]
so that the symmetry 2-spheres are trapped. Reversing the time orientation would, equivalently, describe them as anti-trapped.

\begin{figure}[t]
    \centering
    \includegraphics[width=\linewidth]{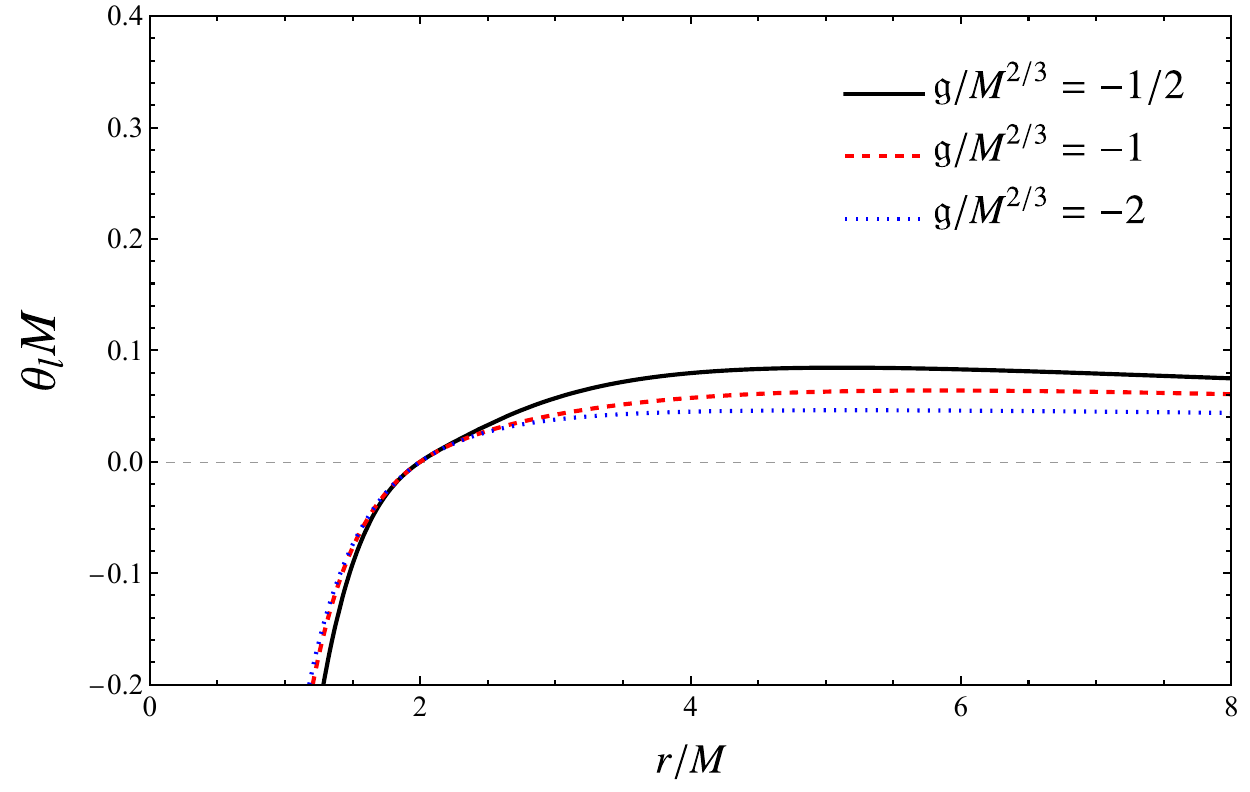}
    \includegraphics[width=\linewidth]{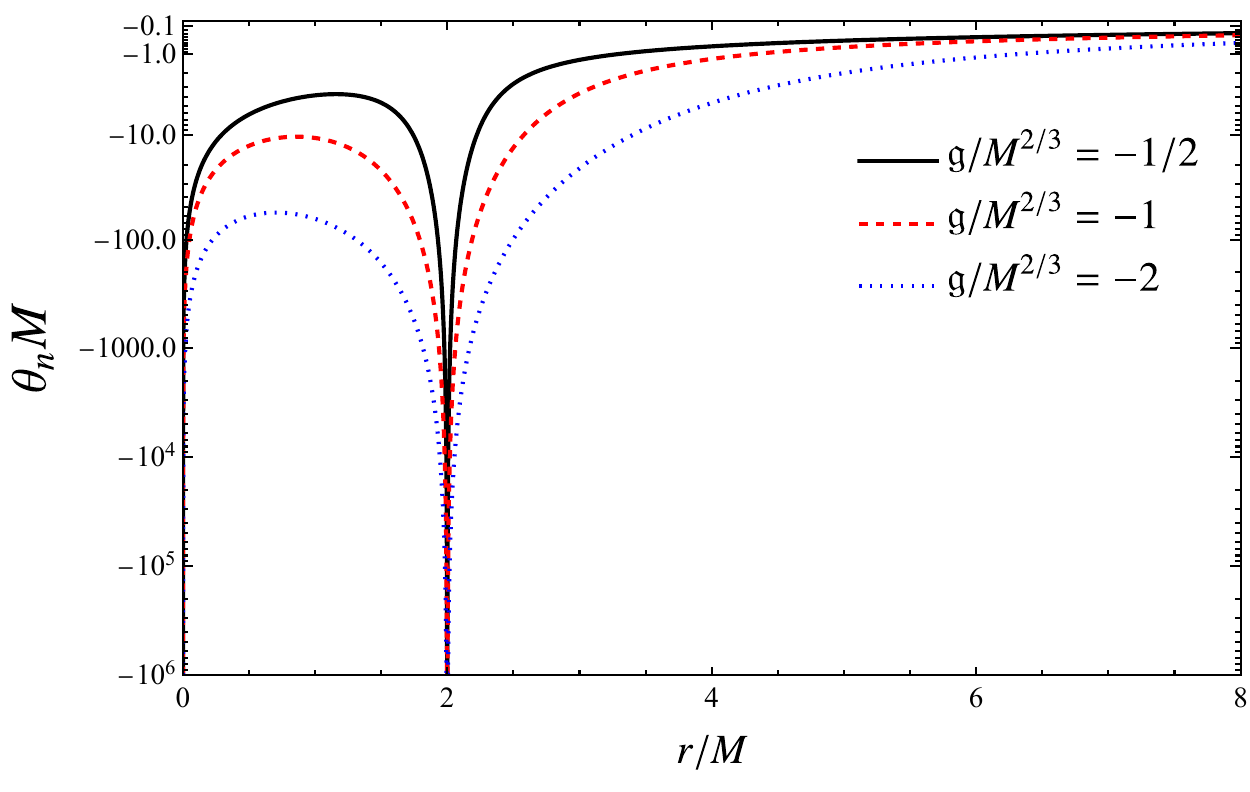}
    \caption{Outgoing and ingoing null expansions. The upper panel shows \(\theta_l\), given by Eq.~\eqref{eqn:thetal}, while the lower panel shows \(\theta_n\), given by Eq.~\eqref{eqn:thetan}. The exterior branch is foliated by normal symmetry 2-spheres, whereas the cosmological branch is foliated by trapped 2-spheres for the time orientation adopted in the text.}
    \label{fig:expansions}
\end{figure}

Using Eq.~\eqref{eqn:xSigma}, the expansions may also be expressed in terms of the areal radius as
\begin{align}
\label{eqn:thetal}
\theta_l
&=
\frac{1}{8r^2}
\left(
\Sigma(r)
+\frac{3\mathfrak{g}}{\Sigma(r)}
\right)
\left[
\left(
\Sigma(r)
+\frac{3\mathfrak{g}}{\Sigma(r)}
\right)^2
-3\mathfrak{g}
\right],
\\
\label{eqn:thetan}
\theta_n
&=
\frac{2}{r}
\left[
\frac{
3\mathfrak{g}
}{
\left(
\Sigma(r)
+\dfrac{3\mathfrak{g}}{\Sigma(r)}
\right)^2
}
-1
\right].
\end{align}
These functions are shown in Fig.~\ref{fig:expansions}. As $r\to 2M$,
$\theta_l\to 0$ whereas $\theta_n\to-\infty$ in the
normalization adopted here. Their product, however,
diverges. The limiting surface is a curvature singularity
and does not belong to the spacetime manifold; it cannot
be identified with a marginally trapped surface.

Since the curvature singularity at \(r=2M\) is not hidden behind a horizon, we next determine whether it can be reached by radial null geodesics in finite affine parameter. In quasiglobal coordinates, the conserved Killing energy is
\[
E=A(x)\dot t\textcolor{blue}{,}
\]
with the overdot denoting differentiation with respect to the affine parameter. For radial null geodesics,
\[
0
=
-A(x)\dot t^{\,2}
+\frac{\dot x^{\,2}}{A(x)},
\]
and therefore
\begin{equation}
\label{eqn:complenetess}
\dot x=\pm E.
\end{equation}
It follows immediately that
\begin{equation}
x(\lambda)
=
x_0\pm E\lambda.
\end{equation}
Using Eq.~\eqref{eqn:rx}, the corresponding areal radius is
\begin{equation}
r(\lambda)
=
2M
+x_0\pm E\lambda
-\frac{9\mathfrak{g}}{4}
\left(x_0\pm E\lambda\right)^{1/3}.
\end{equation}
The singular boundary \(x=0\), corresponding to \(r=2M\), is reached at the finite affine parameter
\begin{equation}
\lambda_s
=
\mp\frac{x_0}{E}.
\end{equation}
The spacetime is therefore null-geodesically incomplete. Conversely, outgoing radial null geodesics can emerge from arbitrarily close to the singular boundary and propagate to arbitrarily large radii in the asymptotically Minkowskian exterior region. The spherical singularity at \(r=2M\) is therefore visible to distant exterior observers.

\begin{figure}[H]
    \centering
    \includegraphics[width=\linewidth]{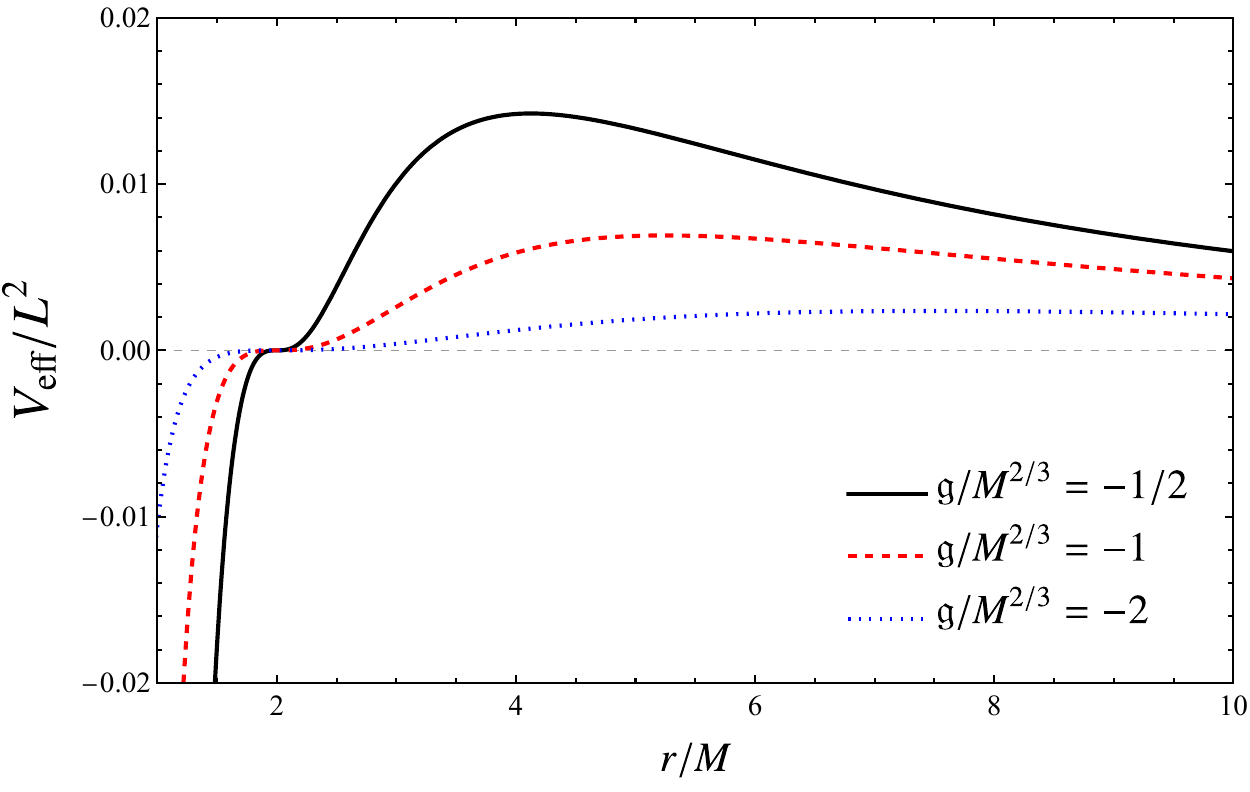}
    \caption{Null geodesics effective potential for different values of \(\mathfrak{g}\). The maximum corresponds to the unstable circular null geodesic defining the exterior photon sphere.}
    \label{fig:V}
\end{figure}

Finally, we consider null geodesics with nonzero angular momentum in the static branch. By spherical symmetry, the motion may be restricted to the equatorial plane, \(\theta=\pi/2\). The radial equation associated to the metric~\eqref{eqn:solution} is
\begin{equation}
\dot r^{\,2}
=
e^{-[\lambda(r)+\nu(r)]}
\left[
E^2
-\frac{L^2e^{\nu(r)}}{r^2}
\right].
\end{equation}
Circular null geodesics satisfy
\[
\dot r=\ddot r=0,
\]
or equivalently
\begin{equation}
\label{eqn:photon}
E^2=V_{\rm eff}(r_c),
\qquad
\left.\frac{dV_{\rm eff}}{dr}\right|_{r=r_c}=0 \ ,
\end{equation}
where
\begin{equation}
V_{\rm eff}(r)
=
L^2\frac{e^{\nu(r)}}{r^2}.
\end{equation}
For the solution~\eqref{eqn:solution}, the extrema occur at
\begin{equation}
r_c=2M,
\qquad
r_c
=
3M-\frac{9}{4}\mathfrak{g}M^{1/3}.
\end{equation}
The first root coincides with the curvature singularity and is therefore not a photon sphere of the regular exterior manifold. The physical exterior photon sphere is located at
\begin{equation}
r_c
=
3M-\frac{9}{4}\mathfrak{g}M^{1/3},
\end{equation}
and is unstable, as illustrated in Fig.~\ref{fig:V}. In the terminology of Ref.~\cite{virbhadra2002gravitational}, the existence of an unstable photon sphere outside the naked spherical singularity classifies the exterior geometry as weakly naked and suggests the possibility of strong gravitational-lensing signatures.

\section{Final remarks}

The FJNW solution provides the canonical example of a static and spherically symmetric scalar-vacuum spacetime in which a non-trivial scalar field replaces a regular black hole horizon by a naked curvature singularity~\cite{Fisher1999,Janis1968}. In this work, we have investigated how this mechanism extends to non-canonical, shift-symmetric \(P(X)\) theories.

Our first result concerns the general separable power-law sector. For a symmetry inheriting radial scalar field, the scalar equation can be integrated entirely in terms of the metric functions. This allows the Einstein-scalar system to be recast in a form from which a simple invariant statement follows: for a non-trivial scalar configuration with finite, non-vanishing areal radius, any zero of the static Killing norm is necessarily a curvature singularity. More precisely,
\[
g_{tt}\rightarrow0
\qquad\Longrightarrow\qquad
R_{\mu\nu}R^{\mu\nu}\rightarrow\infty .
\]
Thus, within the class considered here, the obstruction to a regular black\textcolor{blue}{-}hole horizon is realized directly through curvature blow-up. This result complements previous no-hair and horizon no-go theorems by identifying explicitly how regularity fails in the separable power-law sector.

We illustrated this general result with the conformally invariant model
\[
P(X)=\beta X^2 .
\]
The corresponding spacetime geometry is known from its Rastall-gravity realization~\cite{bronnikov2016static,bronnikov2017duality}, but its interpretation as a \(P(X)\) scalar-vacuum solution reveals a number of distinctive features. The spacetime contains two disconnected Lorentzian branches separated by a spherical curvature singularity at \(r=2M\). The exterior branch is static and asymptotically Minkowskian, although the slow \(r^{-2/3}\) fall-off prevents the existence of a finite ADM mass. The inner branch has Kantowski-Sachs character and is foliated by trapped symmetry 2-spheres for the time orientation adopted here.

A particularly notable feature of the scalar realization is the behavior of the field at the spherical singularity. Both \(\Phi\) and its derivative with respect to the areal radius remain finite as \(r\rightarrow2M\), whereas the kinetic invariant satisfies
\[
|X|\rightarrow\infty .
\]
The singularity is therefore associated with a divergence of the kinetic sector rather than with a divergence of the scalar amplitude itself. In the cosmological branch, the same non-canonical dynamics leads to violations of the standard energy conditions and to a ghost instability, strongly limiting the physical viability of that region.

The causal analysis of the exterior branch further shows that the singular surface is reached by radial null geodesics in finite affine parameter, so that the spacetime is null geodesically incomplete. Conversely, outgoing null rays can emerge from arbitrarily close to the singular boundary and propagate to arbitrarily large radii, making the spherical singularity visible to distant exterior observers. The exterior geometry also admits an unstable photon sphere. In the terminology of Ref.~\cite{virbhadra2002gravitational}, the spacetime is therefore weakly naked, and its null geodesic structure suggests that it may display strong lensing features qualitatively reminiscent of compact black hole geometries.

These results also clarify the relation with scalar no-hair arguments. The curvature obstruction derived here follows directly from the Einstein equations and the integrated scalar dynamics and does not rely on the Bekenstein integration-by-parts argument. Nevertheless, the explicit \(X^2\) solution provides a useful illustration of how the assumptions underlying no-hair theorems may fail. In the exterior region, the would-be horizon is not a regular inner boundary; in addition, the scalar field does not satisfy the asymptotic fall-off usually required for the boundary term at infinity to vanish. The failure is therefore twofold in this particular solution. More generally, our results emphasize that the obstruction to scalar hair need not manifest itself only through the trivialization of the scalar field: it may instead appear through the loss of horizon regularity.


	\section*{Acknowledgements}
	%
	%
    The authors would like to acknowledge Conselho Nacional de Desenvolvimento Científico e Tecnológico (CNPq) and Coordenação de Aperfeiçoamento de Pessoal de Nível Superior (Capes)—Finance Code 001, in Brazil, for partial financial support. This research has further been supported by 
	CIDMA (\url{https://ror.org/05pm2mw36}) under the Portuguese Foundation for Science and Technology (FCT, \url{https://ror.org/ 00snfqn58}), Grants UID/04106/2025 (\url{https://doi.org/10.54499/UID/ 04106/2025}), UID/PRR/04106/2025    
	(\url{https://doi.org/10.54499/UID/PRR/ 04106/2025}), as well as the project Horizon Europe staff exchange (SE) programme HORIZON-MSCA2021-SE-01 Grant No.\ NewFunFiCO-101086251. G. P. R. and L. C. B. C. would like to thank the University of Aveiro, in Portugal, for the kind hospitality during the preparation of this work.

\bibliography{export.bib}
\end{document}